\PassOptionsToPackage{sort}{natbib}%
\documentclass[pdflatex,sn-basic]{sn-jnl}%

\usepackage{graphicx}%
\usepackage{multirow}%
\usepackage{amsmath,amssymb,amsfonts}%
\usepackage{amsthm}%
\usepackage{mathrsfs}%
\usepackage[title]{appendix}%
\usepackage{xcolor}%
\usepackage{textcomp}%
\usepackage{manyfoot}%
\usepackage{booktabs}%
\usepackage{array}%
\usepackage{flafter}%
\usepackage{algorithm}%
\usepackage{algorithmicx}%
\usepackage{algpseudocode}%
\usepackage{listings}%

\theoremstyle{thmstyleone}%

\theoremstyle{thmstyletwo}%

\theoremstyle{thmstylethree}%

\newsavebox{\findingbox}
\newcounter{finding}
\newenvironment{keyfinding}[1]
  {\par\medskip\noindent\begin{lrbox}{\findingbox}%
   \begin{minipage}{\dimexpr\linewidth-1.6em\relax}%
   \refstepcounter{finding}\textbf{Finding \thefinding\ (#1):}\ }
  {\end{minipage}\end{lrbox}%
   \noindent\colorbox{black!7}{%
     \textcolor{black!45}{\rule[-\dp\findingbox]{2.5pt}{\dimexpr\ht\findingbox+\dp\findingbox\relax}}%
     \hspace{0.5em}\usebox{\findingbox}}%
   \par\medskip}

\makeatletter
\newcommand\FloatBarrier{\par\begingroup\let\@elt\relax
  \edef\@tempa{\@botlist\@deferlist\@dbldeferlist}%
  \ifx\@tempa\@empty\else\clearpage\fi\endgroup}
\makeatother

\begin{document}

\title[Temperature and reasoning effort in LLM unit test generation]{Think harder, not hotter? Temperature and reasoning effort in LLM unit test generation}

\author*[1]{\fnm{Simon} \sur{Leunig}}\email{leunigs@hsu-hh.de}

\affil*[1]{\orgname{Helmut Schmidt University Hamburg}, \orgaddress{\city{Hamburg}, \country{Germany}}}

\abstract{\textbf{Context:} Unit-test generation with large language models means choosing a temperature and, for reasoning models, an effort level. Studies usually fix the first, omit the second, and judge tests by coverage or mutation score.

\textbf{Objective:} We measure their effect on six outcomes: line and branch coverage, mutation score, pass rate, and historical-bug detection on whole files (strict) or tests passing on fixed code (green).

\textbf{Method:} Six models produced 41,730 generations for 107 single-function BugsInPy bugs, varying temperature (0.0--1.0) and, on four models, effort. Prompts show fixed code, so detection means catching regressions.

\textbf{Results:} Temperature mostly matters little: after correction, five of 36 linear effects remain, all 3- to 7-point declines on two models. Reasoning matters more. Over no reasoning, its highest level improves all six outcomes on three of four models and multiplies strict detection by 1.8--4.2, mostly through cleaner files, and green detection by 1.2--1.4. On files with a green test, coverage rises less than green detection on all four models, as does mutation score on three, partly because both started higher, though not detectably when only assertion failures count. At equal token cost, the lowest level beats extra non-reasoning samples on distinct bugs in 17 of 20 strict comparisons but only about half the green ones. With a different seed for each generation, temperature zero consistently repeated files for one of six models, and effort settings mean different things across vendors.

\textbf{Conclusions:} For practitioners, reasoning pays off most when every test must pass. For researchers, coverage and mutation score can understate its effect.}


\maketitle

\section{Introduction}\label{sec:intro}

Large language models (LLMs) can generate unit tests that compile, pass, and cover the code under test~\citep{10.1145/3663529.3663839,10329992}. Generating tests in this way involves choosing a sampling temperature and, for reasoning models, a reasoning effort. Evaluations of such tests, however, almost always use a single temperature, such as $0.7$ in \citet{ouedraogo2026prompt} or $0$ in \citet{10.1145/3832093}, and almost never control the reasoning effort. The studies that did vary the temperature~\citep{10.1145/3624032.3624035,11262355,10.1145/3663529.3663839} did not also vary the effort, and they did not score the tests against historical buggy and fixed versions. An exception to the latter is a temperature ablation for bug reproduction with a single method and model~\citep{NEURIPS2024_94f093b4}. Reasoning effort has been varied for agents that write tests from requirements~\citep{qi2026benchmarkingllmagentsbehaviorally} and on general benchmarks~\citep{sun2026effortlevelichoose}, but not in a study that scores tests against historical bugs. To our knowledge, it has therefore not been shown for unit-test generation whether either setting has an effect when tests are scored on the historical buggy and fixed versions of real bugs, or whether that effect is the same for every outcome reported in the literature.

The choice of outcome also matters. Coverage and mutation score are the usual measures in this field~\citep{10.1145/3832093,hamidi2026effectivetraditionaltestcriteria}. However, community guidelines for empirical studies with LLMs ask that metrics be justified for the question at hand, not only by their use in earlier work~\citep{baltes2027guidelines}. This is relevant here, because if a configuration change affects fault detection more than coverage and mutation score on the same files, reporting only these scores understates the change. We therefore measure six outcomes: line coverage, branch coverage, mutation score, pass rate, and two forms of fault detection on a buggy-versus-fixed checkout. \emph{Strict} detection scores each test file as the model wrote it, while \emph{green} detection scores it after removing the tests that fail on the fixed code.

We study these outcomes on 107 single-function Python bugs with historical fixes, taken from the improved fork~\citep{10356690} of BugsInPy~\citep{10.1145/3368089.3417943}. We analyse 41,730 generations from six models served by two providers. For every model and bug, we vary the temperature from $0.0$ to $1.0$ in steps of $0.1$ and draw five samples at each step. For four of the models, we also vary the reasoning effort, at levels chosen for each vendor (Section~\ref{sec:models}).

We ask five research questions:

\begin{itemize}
\item \textbf{RQ1.} Does sampling temperature affect the six outcomes of LLM-generated unit tests?
\item \textbf{RQ2.} Does reasoning effort affect them?
\item \textbf{RQ3.} Do coverage and mutation score track fault detection when reasoning effort changes?
\item \textbf{RQ4.} What do these configurations cost, and how many distinct faults does a given token budget reach?
\item \textbf{RQ5.} Are these configurations reproducible across repeated generations, and does the same effort setting still mean the same thing when the vendor changes?
\end{itemize}

We limit RQ3 to reasoning effort, because temperature does not change most outcomes enough to compare these changes with the change in detection. RQ3 also differs from the well-studied question of whether coverage and mutation score correlate with detection across test suites~\citep{10.1145/3832093,hamidi2026effectivetraditionaltestcriteria,10.1145/2568225.2568271,10.1145/3180155.3180183,10.1145/2635868.2635929}. \citet{konstantinou2026riskcodingtestingempirical} ask a related question about a change in workflow.

The study makes four contributions. First, we measure how temperature and reasoning effort change six outcomes, including detection under a buggy-versus-fixed oracle, on the same 107 real bugs. Second, we show that coverage and mutation score can understate the effect of reasoning on detection. Third, we compare configurations by the distinct faults a token budget reaches, not by detections per token. Fourth, we report how reproducible temperature zero is and how differently vendors implement the same effort setting.

The rest of the paper is organised as follows. Section~\ref{sec:background} defines the measurements, Section~\ref{sec:design} describes the subjects, models, prompts, outcomes, and analysis, and Section~\ref{sec:results} answers the five questions. Section~\ref{sec:discussion} discusses the six outcomes together, Section~\ref{sec:threats} sets out the threats to validity, Section~\ref{sec:related} places the study against prior work, and Section~\ref{sec:conclusion} concludes.

\section{Background}\label{sec:background}

\subsection{Measuring generated tests}\label{sec:measuring}

\textbf{Adequacy and pass rate}: Line coverage, branch coverage, and mutation score are the usual scores for generated tests~\citep{10.1145/3832093,11262355,10.1145/3624032.3624035}. Pass rate is the share of tests in a generated file that pass on the version of the code the model was shown, so it records whether the tests hold on the code they were written against. None of these quantities is a fault oracle: a test can cover every line of a function, kill every mutant, and still miss the historical bug, or find the bug while covering little else~\citep{10.1145/2568225.2568271,10.1145/3180155.3180183,10.1145/2635868.2635929}.

\textbf{Real-fault oracle}: A historically fixed bug with both checkouts gives us a fault oracle. We say that a generated file \emph{detects} the bug if it fails on the buggy checkout and passes on the fixed checkout, and we use that oracle in two ways, strict and green.

\textbf{Strict detection}: The whole generated file is scored against that criterion. One test that fails on the fixed code or that pytest cannot collect is enough to deny the file a detection, even if another test in the same file would have found the bug. A strict detection therefore depends on whether the file is clean, meaning no test in it fails consistently on the fixed checkout, as well as on whether any of its tests detects the bug.

\textbf{Green detection}: Each file is executed five times on each checkout (Section~\ref{sec:eval}). The tests that pass on the fixed checkout in all five runs are the green tests, and the file detects the bug if at least one of them fails on the buggy checkout in all five runs, so the green measure separates detection from file cleanliness. We report both measures in RQ1, RQ2, and RQ4. Every detection effect we report names the measure it comes from. One file illustrates the difference. GPT-5.6 Terra, on bug~22 of thefuck, a tool that corrects mistyped shell commands, at temperature $1.0$, generation 4, wrote four tests. One fails on the fixed checkout, so the file is not a strict detection. Three pass on the fixed checkout, and one of those three fails on the buggy checkout, so the file is a green detection.

\textbf{A regression-testing oracle}: The prompt shows the model the \emph{fixed} function (Section~\ref{sec:prompt}), so neither detection measure captures active fault-finding, the search for a fault the model has not seen. Both ask how well a test written against correct code holds up once the historical defect is reintroduced, which is the regression-testing case. \citet{7372009} generated the tests against the fixed version and executed them on the buggy one, the same arrangement used here. When the prompt contains the buggy function instead, models write more tests that encode the buggy behaviour and fewer that detect the bug, as \citet{10.1145/3832204} reported for 11 models on Java bugs. Most studies of generated tests likewise provide the model with code that is treated as correct~\citep{10.1145/3832204,xue2026distinctdescriptionguidedbranchconsistencyanalysis}. A mutation score can be taken only from tests that pass on that code, which is why RQ3 compares coverage and mutation score with detection in the setting where those scores are usually taken. The prompt never mentions the bug, the oracle, or regression, and asks only for normal behaviour, boundary and edge cases, and expected exceptions (Listing~\ref{lst:prompt}).

\subsection{Temperature and reasoning effort as API controls}\label{sec:knobs}

\textbf{Sampling temperature}: Temperature rescales the next-token distribution before a token is drawn. Division by the temperature is applied to each candidate token's score, and the scores become probabilities only after that. Below 1 the distribution is sharper around the most likely token. Above 1 it is flatter. A temperature of $0$ asks for greedy decoding, while $1.0$ leaves the distribution unchanged~\citep{renze-2024-effect}. Two other request fields can restrict the draw. \texttt{top\_p} keeps the smallest set of most likely tokens whose probabilities add up to at least $p$. \texttt{top\_k} keeps the $k$ most likely tokens. Frequency and presence penalties lower the probability of tokens that have already appeared. Temperature moved problem-solving accuracy little between 0 and 1~\citep{renze-2024-effect}. Performance fell mainly above 1.0, for generated code~\citep{10967317} and on most other tasks~\citep{LI2025242}. Earlier test-generation work varied temperature to score coverage and mutation across a sweep, to pool the suites written at more than one setting, or to select the temperature that performed best for build, pass, and coverage. Those three studies never had both the historical buggy version and the fixed version~\citep[][see Section~\ref{sec:rw-temp}]{11262355,10.1145/3624032.3624035,10.1145/3663529.3663839}. Reasoning effort was not varied either.

\textbf{Reasoning effort}: Vendors accept different values for this second control. A higher effort setting can raise accuracy on general benchmarks, while spending more tokens~\citep{sun2026effortlevelichoose}. OpenAI accepted \texttt{none}, \texttt{low}, \texttt{medium}, \texttt{high}, and \texttt{xhigh} for both identifiers we requested, while on DeepSeek-V4-Pro and GLM-5.2 we used \texttt{high} and \texttt{max}, the two levels their published encoder and chat template distinguish (Section~\ref{sec:rq5}). Reasoning is switched off through a thinking flag on DeepSeek and through \texttt{reasoning\_effort}${}={}$\texttt{none} on GLM (Section~\ref{sec:models}). The value is not a shared compute budget: on the open-weight models the chat template or the encoder converts it into text inside the prompt, and that text differs from model to model (Section~\ref{sec:rq5}). The closed models publish no such template, so we observe only what they accept and reject. We distinguish the \emph{model vendor} that trained the weights from the \emph{provider} that served the request (Section~\ref{sec:models}). Putting chain-of-thought into the user prompt is a different mechanism~\citep{NEURIPS2022_9d560961,ouedraogo2026prompt,ZUBAIR2026115708}, and we do not vary it here.

\subsection{BugsInPy}\label{sec:bugsinpy}

BugsInPy~\citep{10.1145/3368089.3417943} collects 493 historically fixed bugs from 17 Python projects, each with a buggy and a fixed checkout. Test-generation studies draw on it too, from search-based generators~\citep{lukasczyk2023empirical} to LLM-assisted ones~\citep{10172800,vathana2026llmvshumanunit}. We use the improved fork~\citep{10356690}, whose index lists 501 bugs, 477 of them recorded as failing on the buggy checkout and passing on the fixed checkout. Five fresh 2026 reproduction passes on amd64 Ubuntu yield 216--217 such bugs, a decline caused by dependency and tooling drift, as \citet{10356690} found for the original dataset.

\section{Study design}\label{sec:design}

\subsection{Subjects}\label{sec:subjects}

\textbf{Subject filter}: The path from the 501-bug index down to the 107 bugs is a mechanical filter, and each rejection after the first step is recorded in an audit file in the replication package. A fix has to edit exactly one non-test \texttt{.py} file in place and no test file, which 410 of the 501 bugs do. Of those 410, 180 fail on the buggy checkout and pass on the fixed checkout in all five independent reproduction passes. The other 230 are excluded, which removes every pandas, luigi, and sanic bug. Those 180 are also the single-file fixes among the 216 bugs that reproduce in every pass (Section~\ref{sec:bugsinpy}). Of the 180 that remain, an abstract syntax tree (AST) filter keeps the 124 that localise to one qualified function, a step that removes the last PySnooper candidate. Of those 124, 107 built a buggy checkout, a fixed checkout, and a compiled conda environment. The 17 that did not are all matplotlib bugs, and the fork provides no setup script that installs matplotlib for any of them.

\textbf{Fallback localisation}: On 13 of the 107 bugs the fix only adds lines. For these we take the function from the fixed checkout and keep the bug only if the buggy file has the same qualified name. Strict detection is higher on these 13 than on the rest, 33.4\% of generations against 16.7\%. We have no explanation for this difference. Among the tests that detect them, an assertion failure, in the sense of Section~\ref{sec:sens}, is no rarer than on the other bugs, 60.3\% against 55.9\%.

\textbf{Corpus shape}: The twelve projects run on Python 3.6.9 to 3.8.3. The corpus is uneven (Table~\ref{tab:subjects}): four projects supply 76 of the 107 bugs. The functions under test are small, with a median of 18 non-blank lines as the prompt presents them and a median coverage denominator of 11 statements. Line coverage can be measured on 104 bugs and branch coverage on 85: three functions are in files that the project's own coverage configuration excludes, and nineteen more have no branch. Those values are recorded as missing, not as zero.

\begin{table}[htbp]
\caption{Subject programs. Median (min--max) over the bugs of each project. Function SLOC is the non-blank length of the focal function as prompted. Statements, branches, and mutants are denominators on the fixed checkout. A zero statement count marks a function whose file the project's own coverage configuration excludes from reporting, not an empty function.}\label{tab:subjects}
\scriptsize
\setlength{\tabcolsep}{3.5pt}
\begin{tabular}{@{}l r c c c c@{}}
\toprule
Project & Bugs & SLOC & Stmts & Br. & Mut. \\
\midrule
ansible & 3 & 54 (44--55) & 45 (35--49) & 34 (16--36) & 97 (56--109) \\
black & 9 & 34 (10--202) & 20 (0--37) & 8 (0--24) & 25 (2--262) \\
cookiecutter & 2 & 32 (27--36) & 15 (11--18) & 6 (4--8) & 17 (15--18) \\
fastapi & 1 & 10 & 2 & 0 & 1 \\
httpie & 2 & 18 (17--19) & 11 (10--11) & 8 (6--10) & 18 (12--24) \\
keras & 17 & 41 (8--224) & 16 (0--125) & 10 (0--77) & 47 (3--200) \\
scrapy & 12 & 12 (4--28) & 6 (1--16) & 4 (0--10) & 4 (1--30) \\
spacy & 1 & 25 & 20 & 10 & 24 \\
thefuck & 19 & 7 (2--22) & 4 (1--17) & 2 (0--10) & 9 (1--25) \\
tornado & 10 & 17 (7--90) & 13 (4--52) & 7 (0--30) & 13 (2--95) \\
tqdm & 3 & 143 (5--209) & 41 (1--79) & 18 (0--30) & 94 (5--126) \\
youtube-dl & 28 & 28 (5--247) & 15 (2--160) & 11 (2--84) & 38 (4--322) \\
\midrule
all 12 projects & 107 & 18 (2--247) & 11 (0--160) & 6 (0--84) & 16 (1--322) \\
\botrule
\end{tabular}
\end{table}

\subsection{Models and configurations}\label{sec:models}

\textbf{Models and providers}: Six models from five model vendors were served by two providers. The four reasoning models are in the study because their APIs can turn reasoning off, which gives each effort ladder a reasoning-off baseline from that same model. A second GPT-5.6 model is included so that the GPT results do not rest on a single model. Llama-3.3-70B and Qwen3-235B have no effort control and add two open-weight models to the temperature sweep. An arm, as we use the word, is one model at one reasoning setting, and Table~\ref{tab:arms} lists the analysed arms and their providers. From here on we use the short names Luna, Terra, DeepSeek, GLM, Llama, and Qwen.

\begin{table}[htbp]
\caption{Analysed generation arms. Off: 11 temperatures $\times$ 5 samples $\times$ 107 bugs. Each reasoning level: 5 samples $\times$ 107 bugs. $n$ gives the off arm first, then each level. Prec.\ is the serving precision the provider documents, FP8 and FP4 meaning 8-bit and 4-bit floating point, and \emph{n/s} means the provider states none. Collected gives the 2026 dates on which each model's arms ran, reasoning arms included (Section~\ref{sec:internal}).}\label{tab:arms}
\scriptsize
\setlength{\tabcolsep}{2.6pt}
\begin{tabular}{@{}l l l l l r@{}}
\toprule
Model & Provider & Prec. & Levels & Collected & $n$ \\
\midrule
GPT-5.6 Luna & OpenAI batch & n/s & off, low, medium, high, xhigh & 3--4 Aug & 5,885, 535 \\
GPT-5.6 Terra & OpenAI batch & n/s & off, low, medium, high, xhigh & 12 Aug & 5,885, 535 \\
DeepSeek-V4-Pro & Nebius & FP8 & off, high, max & 2--5 Aug & 5,885, 535 \\
GLM-5.2 & Nebius & FP4 & off, high, max & 3 Sep & 5,885, 535 \\
Llama-3.3-70B & Nebius & FP8 & off & 30 Jul & 5,885 \\
Qwen3-235B & Nebius & FP8 & off & 1 Aug & 5,885 \\
\midrule
Analysed & & & & & 41,730 \\
\botrule
\end{tabular}
\end{table}

\textbf{Served identifiers}: We asked OpenAI for \texttt{gpt-5.6-luna} and \texttt{gpt-5.6-terra}, and Nebius for \texttt{deepseek-ai/DeepSeek-V4-Pro}, \texttt{zai-org/GLM-5.2}, \texttt{meta-lla\-ma/Llama-3.3-70B-Instruct} and \texttt{Qwen/Qwen3-235B-A22B-Instruct-2507}. Table~\ref{tab:arms} gives the serving precision Nebius documents for the four models it serves here~\citep{nebius2026catalog}. GLM is served at half the bit width of the other three Nebius models.

\textbf{Grid and levels}: We swept temperature from $0.0$ to $1.0$ in steps of $0.1$ and drew five generations for each bug at each temperature, which we call a cell, using the generation index as the seed. Reasoning ladders follow the levels each vendor's API, encoder, or chat template distinguishes (Table~\ref{tab:arms}), and the GPT request \texttt{reasoning\_effort}${}={}$\texttt{max} returned only errors, since OpenAI answered it with HTTP 400 for both identifiers we requested (Section~\ref{sec:rq5}). What we call reasoning off is not one field: it is \texttt{reasoning\_effort}${}={}$\texttt{none} on GPT and GLM, \texttt{thinking}${}={}$\texttt{false} on DeepSeek, and neither field on Llama and Qwen, which have no reasoning mode. With reasoning on, GPT and DeepSeek~\citep{deepseek2026thinking} do not let a request change temperature, \texttt{top\_p}, or the penalties, so their reasoning arms left these fields out. Nebius, which served DeepSeek, documents a default temperature of 1.0 for a request that leaves the field out~\citep{nebius2026chat}. GLM accepts these fields with reasoning on, so its reasoning arms sent \texttt{temperature}${}={}$1.0. The remaining arms sent \texttt{top\_p}${}={}$1.0 and penalties of zero. OpenAI and Nebius advise changing temperature or \texttt{top\_p}, but not both~\citep{openai2026chat,nebius2026chat}. We follow that advice, and keep \texttt{top\_p} fixed as temperature varies. \texttt{top\_k} was unset on every arm. When a request hit the token cap, we usually raised the cap and requested it again. Ten generations that ran to caps of 32,768 or 98,304 tokens were not repeated and remain in the data.

\textbf{Dropped pilots}: Two models were dropped before the analysis, and their 113 requests, 87 of them answered, are in the replication package but not in the analysis. DeepSeek-V4-Flash degenerated when thinking was disabled, writing 1,162 test methods for a two-line function, and GLM-5.3-Flash failed 35\% of requests with server-side HTTP 504 errors.

\subsection{Prompt and leakage control}\label{sec:prompt}

\textbf{Prompt contents}: Every model received the identical zero-shot \texttt{context} template, with neither a fix diff nor test names. The context adapts the \texttt{fm+fc+c+m+f} focal context of \citet{tufano2021unittestcasegeneration,10.1145/3524842.3528009}, which combines the focal method, the focal class name, constructor and public method signatures, and public fields. The focal function appears in full, docstring included, along with the imports it needs, the module constants and globals it reads, the custom exceptions it raises, and the module-level helper functions it calls. Where the subject is a method, the class header and the constructor are included as well, together with the signatures of the sibling methods it calls and the class attributes it reads.

Listing~\ref{lst:prompt} prints the template as it was sent, apart from line wrapping, which appears only in the printed listing. The subject manifest fills the double-brace placeholders for each bug: \texttt{MINIMAL\_CONTEXT} is the context described above with the focal function removed, and \texttt{FUNCTION\_OR\_METHOD} is either \texttt{function} or \texttt{method}. From each response we keep the code in the first fenced block, skipping an opening fence that is repeated, and if the fence never closes, we keep it only when \texttt{finish\_reason}${}={}$\texttt{stop}.

\lstset{basicstyle=\scriptsize\ttfamily, breaklines=true, columns=flexible,
        breakindent=0pt, xleftmargin=0pt, frame=single, framesep=3pt,
        literate={`}{{\textasciigrave}}1 {'}{{\textquotesingle}}1}
\begin{lstlisting}[caption={The context prompt template, sent to every model on every generation}, label={lst:prompt}]
[SYSTEM]
You are a professional Python developer who writes unit tests.

[USER]
Your task is to write unit tests for the focal {{FUNCTION_OR_METHOD}} `{{FOCAL_NAME}}` from the module `{{MODULE_PATH}}` of the project `{{PROJECT_NAME}}`.

# Context of the focal {{FUNCTION_OR_METHOD}}:
```python
{{MINIMAL_CONTEXT}}

# focal {{FUNCTION_OR_METHOD}} (full implementation)
{{FOCAL_IMPLEMENTATION}}
```

# Requirements:
- Write unit tests using pytest.
- The tests must be self-contained and executable, including all necessary imports.
- Cover the normal behavior, boundary/edge cases, and expected exceptions of the focal {{FUNCTION_OR_METHOD}}.
- Each test must contain at least one assertion.
- Test only the focal {{FUNCTION_OR_METHOD}}; do not test private helpers.

Return ONLY the test code, enclosed in a single Python code block delimited by ```python and ```. Do not include any explanation.
\end{lstlisting}

\textbf{Bare-function pilot}: A bare-function variant (template \texttt{minimal} in the replication package) piloted on Llama detected no bug and left 67 of its 107 outputs uncollectable: without a module path the model cannot write a correct import. The main study therefore uses only the context template.

\textbf{Leakage control}: The prompt shows the \emph{fixed} function, with the comments the fix added to that function stripped by an AST-verified transformation, a step that affected 21 of the 107 bugs. One case is scrapy~15: the fix inserted the comment \texttt{\#~IDNA encoding can fail for too long labels (>63~characters)}, and that comment states the input that triggered the bug. On four bugs the fix changes a docstring, which the strip does not touch. Excluding those four changes no arm mean by 2 points or more.

\subsection{Evaluation of the six outcomes}\label{sec:eval}

\textbf{Five runs per checkout}: Each generated file is executed in the conda environment of its own bug, five times on each checkout, and a test receives a verdict only when all five runs on a checkout agree, extending the five runs that \citet{7372009} used on the fixed version. From those runs we take the pass rate and the two detection verdicts (Section~\ref{sec:measuring}). Coverage and mutation score are measured afterwards on the fixed checkout, only on the green tests and only inside the function under test. Line and branch coverage come from coverage.py~\citep{coveragepy} and the mutation score from mutmut 2.1.0~\citep{mutmut}.

\textbf{Denominators}: The six outcomes are not averaged over the same generations. Detection uses all 41,730 analysed generations, and the 73 without a strict verdict count as non-detections. Pass rate uses the 38,721 generations that produced a runnable file (92.8\%). Coverage and mutation score need a green test, and 33,791 generations have one (81.0\%). Of those, line coverage is present on 32,765 and mutation score on 33,666. Most of the absent line coverage is due to the three bugs whose focal file the project's own coverage configuration leaves out, and most of the absent mutation scores to files on which mutmut's own test run failed. Branch coverage is present on 26,611 (63.8\% of all generations), largely because many focal functions have no branch. A generation whose file never ran is recorded as missing, not as zero. The missing values are not scattered at random: a configuration that produces more files with a green test makes these sets larger, so the generations an outcome is averaged over can change with the treatment. Each outcome is averaged only over the generations on which it could be measured, a scoring we call \emph{defined-only}. \emph{Zero-scoring}, reported in RQ3 and in the sensitivity analysis, does the opposite: a missing value is set to 0, and every generation enters (Sections~\ref{sec:rq3} and~\ref{sec:sens}). RQ3 applies the rule only to bugs on which the outcome is measured at least once, while the sensitivity analysis applies it to all 107, so the two sections are not scoring the same bugs. A bug with no measurement is kept in the sensitivity version and contributes a slope of zero, with no rise or fall across the sweep.

\textbf{Per-bug environments}: Each bug determines the tool versions it runs under, and the same conda environment is reused for every model, every temperature, every reasoning level, and every repetition. Fifty-three environments cover the 107 bugs, and Table~\ref{tab:tools} lists what is installed in them. The effects of temperature and reasoning are estimated inside a bug, and each bug has one environment, so a difference in tool version from one bug to the next cannot bias them.

\begin{table}[htbp]
\caption{Evaluation-tool versions by bug. mutmut is pinned, while coverage.py and pytest follow subject pins or the resolver.}\label{tab:tools}
\scriptsize
\setlength{\tabcolsep}{4pt}
\begin{tabular}{@{}l p{0.72\linewidth}@{}}
\toprule
Tool & Versions (bugs) \\
\midrule
mutmut & 2.1.0 (107) \\
coverage.py & 7.2.7 (77), 7.6.1 (12), 5.0.4 (9), 6.2 (5), 5.1 (4) \\
pytest & 7.1.2 (38), 3.10.1 (19), 5.4.3 (19), 8.3.5 (13), 7.4.4 (9), 5.4.2 (6), 6.2.4 (2), 7.0.1 (1) \\
Python & 3.7 (77), 3.8 (22), 3.6 (8) \\
\botrule
\end{tabular}
\end{table}

\subsection{Analysis}\label{sec:analysis}

\textbf{Per-bug slope}: For each bug we average the five generations at a temperature, fit an ordinary least-squares line through the bug's 11 temperature means, and take the slope of that line as the change across the $0.0$--$1.0$ sweep~\citep{Matthews230}. A bug enters a coverage, mutation, or pass-rate slope only if the outcome is measurable at 8 or more of the 11 temperatures. Detection is always measurable, so all 107 bugs enter there.

\textbf{Analysis plan}: We wrote the analysis plan after the data were in, and later changed one rule. An earlier rule admitted a bug once the outcome was measurable at three or more temperatures, and that rule admitted slopes as steep as $-250$ points. The rule used here requires 8 of the 11 temperatures. After correction, the same five tests survive under both rules (Section~\ref{sec:sens}).

\textbf{Bug-clustered bootstrap}: Every interval in the paper is a 95\% percentile bootstrap~\citep{arcuri2014hitchhiker} over the bugs that enter each estimate, with 10,000 resamples and the bugs as clusters. The bootstrap does not assume normally distributed outcomes, an assumption \citet{kitchenham2017robust} warn against for software engineering data. Each $p$-value comes from those same resamples: it is twice the smaller share of resamples on either side of zero, with a floor of $1/10{,}000$. A value of $p=0.0001$ means that not one resample crossed zero. An effect counts as detectable when its 95\% interval excludes zero. The temperature slopes, the RQ2 tests against all 11 temperatures, and the RQ3 gaps must also survive Benjamini--Hochberg correction ($q<0.05$). Other effects, such as the RQ2 effects against pooled reasoning-off, the zero-scored gains, and the RQ4 margins, are not corrected. We do not resample projects: there are only twelve, and four of them supply 76 of the 107 bugs.

\textbf{One family of 36}: The 36 model$\times$outcome temperature tests are corrected once with Benjamini--Hochberg~\citep{benjamini1995fdr,85187077-571a-3805-9066-8748e3a77c3f}. RQ1 asks one question of the whole sweep, so we treat the 36 tests as one family rather than as six families of six. Section~\ref{sec:rq1} reports what a per-model family would give, and Table~\ref{tab:slopes} gives the uncorrected $p$ beside $q$, the $p$-value after Benjamini--Hochberg adjustment.

\textbf{Against the off baseline}: For a given bug, the reasoning effect is that bug's mean at the effort level, minus its mean over the 55 generations with reasoning off, counting only those on which the outcome was measured. The difference is left in percentage points. Dividing by the distance remaining to 100\% would not mean the same thing on every outcome. Line coverage reaches 100\% in at least one generation on 97 of 104 bugs. Mutation score does so on only 68 of 107, and on the other 39, equivalent mutants may be the cap~\citep{10.1145/2635868.2635929}. A reasoning arm does not sweep temperature, so each level is compared with each of the 11 reasoning-off temperatures separately, and Table~\ref{tab:reasoning} counts how many of those 11 give an interval above zero. Requiring all 11 intervals to lie above zero is an intersection--union test~\citep{Berger01111982}, whose error-rate guarantee holds only for a single row. The 24 rows of Table~\ref{tab:reasoning} have no such guarantee as a group. We correct them separately, by Benjamini--Hochberg, and the $p$-value submitted for a row is the largest among its 11.

\textbf{RQ3 on the same files}: For a given bug, green detection is the share of files that contain a green test, multiplied by the detection rate among those files. The change under reasoning is split into those two factors and then averaged over the two orders in which the split can be taken. If one arm of a bug has no green test, that bug's whole change is attributed to the share. The 12 gaps between the green-detection gain on files with a green test and the adequacy gains are corrected together, as their own Benjamini--Hochberg family.

\textbf{Cost, counts, and correlations}: Cost is the provider's billed \texttt{total\_tokens}. How many distinct bugs a budget reaches is the exact expected count from drawing without replacement inside each bug's generations, then adding those counts across bugs. A reasoning level that has $k$ generations per bug, with $k$ from one to five, is compared with reasoning-off at the same total tokens, with the reasoning-off value interpolated from its curve. The margin receives a bug-bootstrap interval. A margin of at least one bug in either direction counts as a lead or a loss, and a smaller margin as a tie. Lowest effort means \texttt{low} on GPT and \texttt{high} on DeepSeek and GLM, and the top level means \texttt{xhigh} on GPT and \texttt{max} on DeepSeek and GLM. Pearson $r$ is reported only as a description, not as a test.

\section{Results}\label{sec:results}

\subsection{RQ1: sampling temperature}\label{sec:rq1}

\begin{figure}[htbp]
\centering
\includegraphics{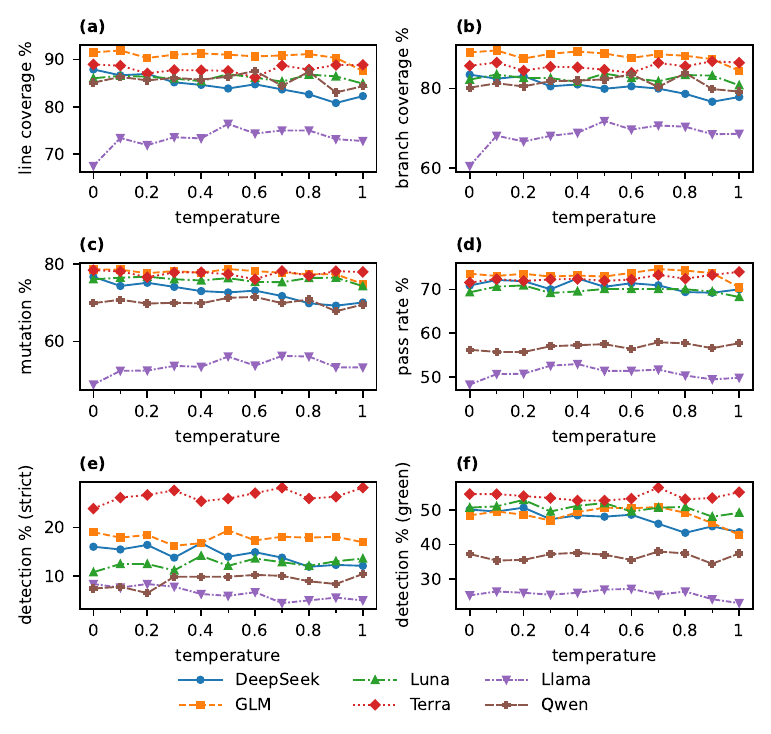}
\caption{Six outcomes across sampling temperature $0.0$--$1.0$ for six models. Each point averages the generations at that temperature. For coverage, mutation score, and pass rate, the average keeps only the generations on which that outcome was measured.}\label{fig:sweep}
\end{figure}

After correction, few of the temperature effects remain. Figure~\ref{fig:sweep} plots all six outcomes across the temperature sweep, and Table~\ref{tab:slopes} reports the per-bug slopes.

\begin{table}[htbp]
\caption{Slopes for temperature across the $0.0$--$1.0$ sweep. Eff.\ is the mean, over bugs, of the least-squares slope fitted inside each bug, in percentage points from temperature $0.0$ to $1.0$. CI is the 95\% confidence interval, a bug-clustered bootstrap (Section~\ref{sec:analysis}), and $n$ counts the bugs that enter the row. Benjamini--Hochberg over all 36 tests gives $q$. An asterisk marks a row whose interval excludes zero before that correction.}\label{tab:slopes}
\scriptsize
\setlength{\tabcolsep}{2.4pt}
\begin{tabular}{@{}l l r r@{\hspace{7.6pt}}r r r@{}}
\toprule
Model & Outcome & Eff. & 95\% CI & $n$ & $p$ & $q$ \\
\midrule
DeepSeek & line & $-5.99$ & $[-9.10,-2.99]\rlap{$^*$}$ & 93 & 0.0002 & 0.002 \\
 & branch & $-6.17$ & $[-9.43,-2.92]\rlap{$^*$}$ & 76 & 0.0001 & 0.002 \\
 & mutation & $-6.71$ & $[-9.73,-3.83]\rlap{$^*$}$ & 96 & 0.0001 & 0.002 \\
 & pass & $-2.16$ & $[-5.38,+1.16]$ & 104 & 0.1928 & 0.538 \\
 & strict & $-4.33$ & $[-8.17,-0.88]\rlap{$^*$}$ & 107 & 0.0116 & 0.070 \\
 & green & $-6.75$ & $[-10.94,-2.58]\rlap{$^*$}$ & 107 & 0.0022 & 0.016 \\
GLM & line & $-1.44$ & $[-3.23,+0.96]$ & 94 & 0.2052 & 0.538 \\
 & branch & $-2.98$ & $[-4.38,-1.58]\rlap{$^*$}$ & 76 & 0.0002 & 0.002 \\
 & mutation & $-1.41$ & $[-3.57,+1.19]$ & 97 & 0.2632 & 0.538 \\
 & pass & $-0.76$ & $[-3.85,+2.43]$ & 104 & 0.6294 & 0.839 \\
 & strict & $-0.63$ & $[-4.47,+3.18]$ & 107 & 0.7436 & 0.923 \\
 & green & $-2.80$ & $[-6.97,+1.27]$ & 107 & 0.1814 & 0.538 \\
Luna & line & $-0.60$ & $[-2.77,+1.39]$ & 95 & 0.5670 & 0.785 \\
 & branch & $-0.98$ & $[-3.57,+1.45]$ & 77 & 0.4404 & 0.661 \\
 & mutation & $-0.90$ & $[-2.71,+0.91]$ & 98 & 0.3288 & 0.538 \\
 & pass & $-0.98$ & $[-2.92,+0.97]$ & 103 & 0.2994 & 0.538 \\
 & strict & $+1.63$ & $[-0.49,+3.70]$ & 107 & 0.1288 & 0.464 \\
 & green & $-2.28$ & $[-4.71,+0.15]$ & 107 & 0.0678 & 0.290 \\
Terra & line & $+0.78$ & $[-0.81,+2.62]$ & 97 & 0.3822 & 0.598 \\
 & branch & $+1.31$ & $[-0.71,+3.58]$ & 78 & 0.2220 & 0.538 \\
 & mutation & $+0.05$ & $[-1.62,+2.00]$ & 100 & 0.9980 & 0.998 \\
 & pass & $+1.48$ & $[-1.08,+4.28]$ & 107 & 0.2776 & 0.538 \\
 & strict & $+2.07$ & $[-1.94,+6.12]$ & 107 & 0.3052 & 0.538 \\
 & green & $+0.19$ & $[-3.89,+4.44]$ & 107 & 0.9448 & 0.998 \\
Llama & line & $+1.98$ & $[-1.96,+5.93]$ & 84 & 0.3282 & 0.538 \\
 & branch & $+2.68$ & $[-2.36,+7.66]$ & 69 & 0.2970 & 0.538 \\
 & mutation & $+2.04$ & $[-1.75,+6.05]$ & 87 & 0.3108 & 0.538 \\
 & pass & $+0.91$ & $[-3.37,+5.11]$ & 99 & 0.6734 & 0.866 \\
 & strict & $-3.77$ & $[-8.14,-0.07]\rlap{$^*$}$ & 107 & 0.0464 & 0.239 \\
 & green & $-1.63$ & $[-6.64,+3.04]$ & 107 & 0.4890 & 0.704 \\
Qwen & line & $-0.02$ & $[-3.24,+3.23]$ & 82 & 0.9952 & 0.998 \\
 & branch & $+0.44$ & $[-3.25,+4.04]$ & 66 & 0.8094 & 0.940 \\
 & mutation & $+0.05$ & $[-2.86,+2.99]$ & 85 & 0.9746 & 0.998 \\
 & pass & $+0.37$ & $[-2.36,+3.05]$ & 102 & 0.7922 & 0.940 \\
 & strict & $+2.29$ & $[-0.27,+4.72]$ & 107 & 0.0726 & 0.290 \\
 & green & $+0.20$ & $[-3.08,+3.64]$ & 107 & 0.9002 & 0.998 \\
\botrule
\end{tabular}
\end{table}

Of the 36 tests in Table~\ref{tab:slopes}, five survive Benjamini--Hochberg correction. From one end of the sweep to the other, DeepSeek's line coverage, branch coverage, and mutation score each fall by 6 to 7 points ($q=0.002$), its green detection falls by 6.8 points ($q=0.016$), and GLM's branch coverage falls by 3 points ($q=0.002$). DeepSeek's strict detection and Llama's strict detection have intervals that exclude zero, but neither survives the correction ($q=0.070$ and $q=0.239$). With one family per model, DeepSeek's strict detection would survive ($q=0.014$).

After correction, 31 of the 36 tests are not detectable, and many of their intervals stay wide. On each outcome the bound farthest from zero among them lies between 5.4 and 8.2 points, and that bound is Llama's, DeepSeek's, or GLM's. On Llama the strict-detection bound is larger than its 6.5\% strict-detection rate itself.

The temperature setting did change the sampled output. On every model, the mean pairwise Jaccard similarity of the non-blank lines in the five files of a cell decreases as temperature rises, from 0.27--0.99 at $0.0$ to 0.07--0.24 at $1.0$. The per-bug slope of Table~\ref{tab:slopes} captures only a straight-line change. A check outside the plan finds Llama's line coverage, branch coverage, and mutation score lowest at temperature 0 and highest in the middle of the sweep ($q=0.002$ for each), and GLM's green detection highest in the middle and lowest at $1.0$ ($q=0.022$, quadratic terms, Benjamini--Hochberg over the 36).

\begin{keyfinding}{RQ1}
After correction, no linear temperature effect on pass rate survives, and the only declines left are 6 to 7 points of coverage, mutation score, and green detection on DeepSeek and 3 points of branch coverage on GLM. The intervals of the tests that do not survive still leave room for a linear effect as large as $8.2$ points.
\end{keyfinding}

\FloatBarrier
\subsection{RQ2: reasoning effort}\label{sec:rq2}

\begin{figure}[htbp]
\centering
\includegraphics{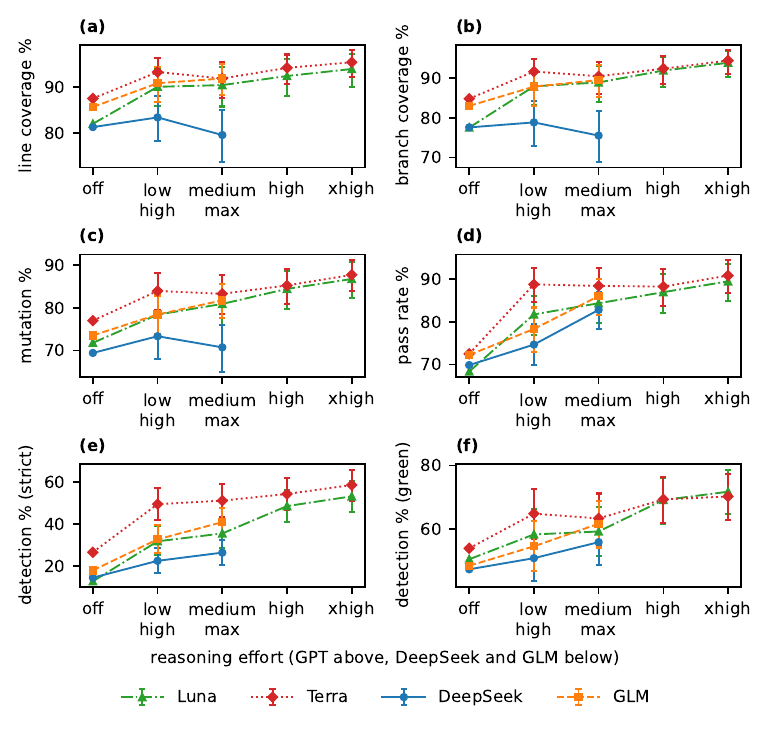}
\caption{Reasoning-effort ladders against the pooled reasoning-off baseline, all six outcomes. The x-axis is an ordering, not a scale that can be compared across vendors: each tick names the GPT level on its upper line and the DeepSeek and GLM level on its lower line. The reasoning-off point averages every bug measured with reasoning off and carries no interval, so a drawn rise can differ from the paired per-bug effect by up to 1.5 points at the top level (Table~\ref{tab:reasoning}) and up to 3.2 points at a lower level. Each level's interval is a 95\% bug-clustered percentile bootstrap of that level's own mean, not of the difference from reasoning-off.}\label{fig:reasoning}
\end{figure}

All six outcomes move at the top reasoning level on Luna, on Terra, and on GLM. DeepSeek is the exception: there the gains are in pass rate and in the two detection measures, not in coverage or mutation score. Table~\ref{tab:reasoning} reports the top level against the pooled 55-generation off baseline, and Figure~\ref{fig:reasoning} shows the ladders.

\begin{table}[htbp]
\caption{Top reasoning level versus pooled reasoning-off (55 generations). Eff.\ is the mean per-bug difference in percentage points, and CI its 95\% bug-clustered bootstrap confidence interval. Beat is how many of the 11 reasoning-off temperatures the level beats with a paired interval excluding zero. After Benjamini--Hochberg across the 24 rows, every 11/11 remains.}\label{tab:reasoning}
\scriptsize
\setlength{\tabcolsep}{3pt}
\begin{tabular}{@{}l l r r r@{}}
\toprule
Model & Outcome & Eff. & 95\% CI & Beat \\
\midrule
Luna xhigh & line & $+11.4$ & $[+6.5,+16.8]$ & 11/11 \\
 & branch & $+15.6$ & $[+10.0,+21.7]$ & 11/11 \\
 & mutation & $+14.4$ & $[+9.8,+19.5]$ & 11/11 \\
 & pass & $+21.4$ & $[+16.7,+26.4]$ & 11/11 \\
 & strict & $+40.6$ & $[+34.0,+47.2]$ & 11/11 \\
 & green & $+21.3$ & $[+14.6,+28.0]$ & 11/11 \\
Terra xhigh & line & $+8.1$ & $[+4.8,+12.0]$ & 11/11 \\
 & branch & $+9.6$ & $[+5.7,+14.2]$ & 11/11 \\
 & mutation & $+11.0$ & $[+7.4,+15.0]$ & 11/11 \\
 & pass & $+18.6$ & $[+14.0,+23.5]$ & 11/11 \\
 & strict & $+32.2$ & $[+25.6,+38.9]$ & 11/11 \\
 & green & $+16.3$ & $[+10.5,+22.4]$ & 11/11 \\
DeepSeek max & line & $-1.7$ & $[-6.3,+2.9]$ & 0/11 \\
 & branch & $-2.1$ & $[-6.8,+2.7]$ & 0/11 \\
 & mutation & $+1.3$ & $[-2.9,+5.6]$ & 0/11 \\
 & pass & $+12.9$ & $[+9.0,+17.1]$ & 11/11 \\
 & strict & $+12.0$ & $[+7.2,+16.9]$ & 11/11 \\
 & green & $+8.5$ & $[+2.9,+14.2]$ & 8/11 \\
GLM max & line & $+4.8$ & $[+2.2,+7.9]$ & 10/11 \\
 & branch & $+5.5$ & $[+2.5,+9.1]$ & 9/11 \\
 & mutation & $+7.0$ & $[+4.3,+10.0]$ & 11/11 \\
 & pass & $+13.8$ & $[+10.4,+17.3]$ & 11/11 \\
 & strict & $+23.1$ & $[+18.0,+28.1]$ & 11/11 \\
 & green & $+13.2$ & $[+8.8,+17.7]$ & 11/11 \\
\botrule
\end{tabular}
\end{table}

On Luna, Terra, and GLM every interval excludes zero (Table~\ref{tab:reasoning}), and the gains run from 4.8 points on GLM's line coverage to 40.6 on Luna's strict detection. The gains are largest on Luna and smallest on GLM. All three beat reasoning-off at every one of the 11 temperatures on both detection measures, and GLM falls short only on coverage, beating 10 of the 11 on line and 9 on branch coverage.

At \texttt{max}, DeepSeek raises the pass rate by 12.9 points, strict detection by 12.0 points, and green detection by 8.5 points. That level beats every one of the 11 off temperatures on strict detection, but only 8 of them on green detection. Its line coverage ($-1.7$), branch coverage ($-2.1$), and mutation score ($+1.3$) show no detectable change, and it beats none of those 11 temperatures on those three scores.

The Terra ladder is not monotone on green detection, where \texttt{low} exceeds \texttt{medium}, while strict detection rises with each named level on both GPT models (Figure~\ref{fig:reasoning}).

On green detection the top level yields 1.27 to 1.42 times as many detections as reasoning-off on Luna, Terra, and GLM, and 1.18 times as many on DeepSeek. The strict multipliers of 1.84 to 4.22 are larger mainly because reasoning produces cleaner files: the share of clean files rises from 18.2--36.6\% to 38.5--72.7\%, so fewer files have even one failing test, which rules out a strict detection. The number of tests does not explain the difference (Section~\ref{sec:construct}).

Table~\ref{tab:fail} gives failure categories as a share of strict failures with reasoning off: broken tests account for 81.1--86.0\% of those failures, while genuine misses are 3.2--13.6\%. Strict detection therefore depends on whether the model wrote a clean file at least as much as on whether its tests detect the bug, which is why both measures are reported in RQ1, RQ2, and RQ4.

\begin{table}[htbp]
\caption{Failure categories of the reasoning-off arms as a share of strict failures (generations whose strict verdict is not \texttt{bug\_found}). \emph{none}: no strict verdict. \emph{broken}: a test fails or errors on the fixed checkout. \emph{n/c}: the file does not compile. \emph{flaky}: outcomes unstable across the five runs. \emph{inc.}: a skipped or absent side, so neither claim can be made. \emph{missed}: the file passes on both checkouts. \emph{unc.}: a collection error, or no tests collected.}\label{tab:fail}
\scriptsize
\setlength{\tabcolsep}{3.2pt}
\begin{tabular}{@{}l r r r r r r r@{}}
\toprule
Model & none & broken & n/c & flaky & inc. & missed & unc. \\
\midrule
DeepSeek & 0.2 & 84.0 & 0.8 & 0.0 & 0.1 & 7.8 & 7.1 \\
GLM & 0.2 & 82.6 & 1.8 & 0.0 & 0.5 & 8.5 & 6.2 \\
Luna & 0.0 & 86.0 & 1.9 & 0.0 & 0.1 & 6.4 & 5.6 \\
Terra & 0.1 & 83.0 & 0.7 & 0.0 & 0.7 & 13.6 & 1.8 \\
Llama & 0.1 & 81.1 & 1.8 & 0.0 & 1.1 & 3.2 & 12.6 \\
Qwen & 0.4 & 84.3 & 1.4 & 0.0 & 0.1 & 4.8 & 9.0 \\
\botrule
\end{tabular}
\end{table}

\begin{keyfinding}{RQ2}
On Luna, Terra, and GLM the top reasoning level improves all six outcomes and multiplies green detection by $1.3\times$ to $1.4\times$, while on DeepSeek the green-detection multiplier is $1.2\times$ and pass rate and detection rise, but under defined-only scoring there is no detectable gain in coverage or mutation score. The strict multipliers, $1.8\times$ to $4.2\times$, are large mostly because the files are cleaner.
\end{keyfinding}

\begin{keyfinding}{RQ2}
Because, with reasoning off, 81.1--86.0\% of strict failures come from a test that fails on the fixed code, strict detection depends on whether the file is clean at least as much as on whether a test finds the bug. The prompt shows the fixed function, so both measures capture regression detection.
\end{keyfinding}

\subsection{RQ3: coverage and mutation score versus detection}\label{sec:rq3}

Coverage and mutation score do not simply follow green detection. Even on files that already have a green test, the green-detection gain is detectably larger than the branch-coverage and line-coverage gains on all four models, and larger than the mutation-score gain on three. Across bugs, line coverage and mutation score agree with each other ($r=0.898$) more than either agrees with green detection ($r=0.522$ and $0.579$). RQ3 asks a different question: whether coverage and mutation score shift when detection shifts, once reasoning is turned on.

A file with no green test has no coverage and no mutation score, so Table~\ref{tab:rq3} puts the reasoning gain in those scores next to the gain in green detection on the same files. Even on these files, green detection rises by 4.9 to 11.0 points more than line coverage, branch coverage, and mutation score on Luna, DeepSeek, and GLM, and more than line and branch coverage on Terra ($q \leq 0.046$ over the 12 gaps). Terra's mutation-score gap is not detectable ($q=0.278$), and DeepSeek's only just survives the correction ($q=0.046$). From bug to bug, the two gains rise and fall together ($r=+0.46$ to $+0.73$). The adequacy scores also had less room to rise: before reasoning they already stood 14 to 30 points above green detection.

\begin{table}[htbp]
\caption{How much the top level gains over pooled reasoning-off, counted only on files that have a green test. Det.\ is how much green detection rises among those files, and Outc.\ is how much the named outcome rises when averaged over the same files. Gap is Det.\ minus Outc., each rounded on its own, with a 95\% bug-clustered bootstrap confidence interval (CI) and a Benjamini--Hochberg $q$ across the 12 gaps. Zero-sc.\ is how much the outcome rises when a generation on which it could not be measured counts as 0, on the bugs where it is measured at least once in any arm.}\label{tab:rq3}
\scriptsize
\setlength{\tabcolsep}{2.8pt}
\begin{tabular}{@{}l l r r r r r r r@{}}
\toprule
Model & Outcome & Det. & Outc. & Gap & 95\% CI & $q$ & Zero-sc. & 95\% CI \\
\midrule
Luna xhigh & line & $+22.4$ & $+11.4$ & $+11.0$ & $[+6.1,+16.2]$ & 0.001 & $+12.2$ & $[+6.8,+18.1]$ \\
 & branch & $+23.6$ & $+15.6$ & $+8.0$ & $[+3.0,+13.1]$ & 0.003 & $+15.3$ & $[+9.1,+22.0]$ \\
 & mutation & $+22.4$ & $+14.4$ & $+7.9$ & $[+3.3,+12.9]$ & 0.002 & $+13.7$ & $[+8.7,+18.9]$ \\
Terra xhigh & line & $+13.6$ & $+8.1$ & $+5.5$ & $[+0.4,+10.6]$ & 0.042 & $+12.9$ & $[+7.9,+18.5]$ \\
 & branch & $+16.4$ & $+9.6$ & $+6.8$ & $[+1.6,+12.1]$ & 0.014 & $+16.6$ & $[+11.0,+22.7]$ \\
 & mutation & $+13.9$ & $+11.0$ & $+2.9$ & $[-2.3,+8.3]$ & 0.278 & $+14.2$ & $[+9.5,+19.2]$ \\
DeepSeek max & line & $+5.3$ & $-1.7$ & $+7.1$ & $[+1.9,+12.4]$ & 0.012 & $+2.0$ & $[-3.4,+7.5]$ \\
 & branch & $+7.0$ & $-2.1$ & $+9.1$ & $[+4.0,+14.4]$ & 0.002 & $+2.7$ & $[-3.3,+9.1]$ \\
 & mutation & $+6.3$ & $+1.3$ & $+5.0$ & $[+0.1,+9.8]$ & 0.046 & $+4.5$ & $[-0.2,+9.3]$ \\
GLM max & line & $+11.3$ & $+4.8$ & $+6.5$ & $[+2.9,+10.3]$ & 0.001 & $+8.1$ & $[+4.5,+11.9]$ \\
 & branch & $+11.8$ & $+5.5$ & $+6.3$ & $[+2.1,+10.8]$ & 0.004 & $+9.6$ & $[+5.9,+13.6]$ \\
 & mutation & $+11.9$ & $+7.0$ & $+4.9$ & $[+1.1,+8.9]$ & 0.014 & $+9.8$ & $[+6.6,+13.0]$ \\
\botrule
\end{tabular}
\end{table}

Part of the green-detection gain comes from more files with any green test: 3.0 to 4.5 points on the four models, with every interval excluding zero, Luna's only just. On DeepSeek that part is 4.3 [$+1.8$, $+7.1$] of the 8.5 points. The rest comes from the green-detection rate among files with a green test, which changes by $+6.3$ [$-0.1$, $+12.8$] points. That change does not enter the gain in full. Each bug contributes it only in proportion to how many of its files have a green test. That change is not detectable, and neither is DeepSeek's change in coverage or in mutation score.

Table~\ref{tab:rq3} averages each outcome over the generations on which it could be measured, the defined-only scoring of Section~\ref{sec:eval}. On DeepSeek the measured set is larger once reasoning is switched on: line coverage is present on 80\% of the reasoning-off generations and on 87\% of the generations at \texttt{max}. Under zero-scoring, which puts both arms on the same generations, DeepSeek's line coverage changes by $+2.0$ rather than $-1.7$, and its mutation score by $+4.5$ rather than $+1.3$, neither detectably. No outcome on any model then has a negative point estimate (Table~\ref{tab:rq3}). Against green detection taken over every generation, with a missing value scored as zero, the gaps remain detectable for Luna's three outcomes, DeepSeek's branch coverage, and, only just ($q=0.047$), GLM's line coverage. If a green detection is counted only when a test fails on an assertion (assertion-only detection, Section~\ref{sec:sens}), no gap remains detectable.

\begin{keyfinding}{RQ3}
On files with a green test, green detection rises 4.9 to 11.0 points further than coverage and mutation score on Luna, DeepSeek, and GLM and further than coverage on Terra, partly because those scores started higher. Some gaps remain on three models under zero-scoring and none under assertion-only detection, and more green-test files supply 3.0 to 4.5 points of each green-detection gain.
\end{keyfinding}

\subsection{RQ4: cost and distinct faults}\label{sec:rq4}

\begin{figure}[htbp]
\centering
\includegraphics{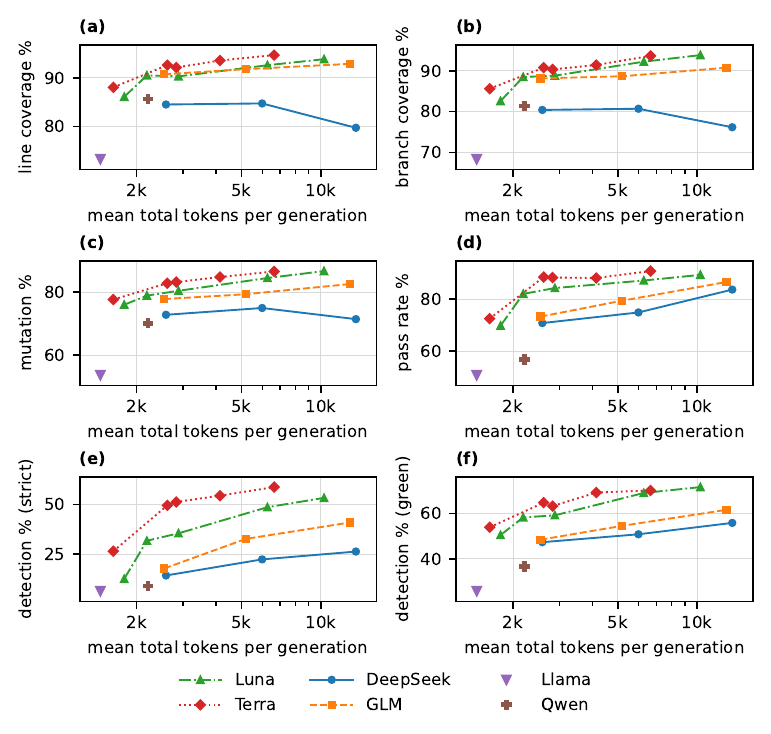}
\caption{Each outcome plotted against the mean billed tokens of a generation, with the token axis logarithmic. For a reasoning model the line runs from the reasoning-off arm to the top effort level, and its slope is the return on the added tokens. Llama and Qwen have no effort control, so each is one point. Each point is an arm mean pooled over generations, not the paired per-bug difference of Table~\ref{tab:reasoning}.}\label{fig:frontier}
\end{figure}

We hold the token budget fixed and count distinct faults, not detections per token. Under strict detection, reasoning is ahead of extra samples in most of the comparisons. Under green detection that pattern weakens: the top and the lowest effort level are each ahead in only about half of the comparisons. Table~\ref{tab:cost} records billed tokens, tests per file, strict and green detection, and tokens per strict detection for the analysed arms. Figure~\ref{fig:frontier} plots each outcome against the mean tokens a generation costs.

\begin{table}[htbp]
\caption{Generation cost for the analysed arms. Tests is the mean number of tests in a generated file, over the files that contain at least one test. Column tot.\ tok gives the mean billed total tokens per generation, strict\% and green\% give the two detection rates, and tok/det gives the tokens spent per strict detection. The arms below account for 112.3~M billed tokens, 71.9~M of them on Nebius and 40.4~M on OpenAI.}\label{tab:cost}
\scriptsize
\setlength{\tabcolsep}{2.6pt}
\begin{tabular}{@{}l r r r r r r@{}}
\toprule
Arm & $n$ & tests & tot. tok & strict\% & green\% & tok/det \\
\midrule
DeepSeek off & 5,885 & 19.2 & 2,585 & 14.4 & 47.3 & 18,001 \\
DeepSeek high & 535 & 13.2 & 5,987 & 22.4 & 50.8 & 26,691 \\
DeepSeek max & 535 & 15.9 & 13,583 & 26.4 & 55.9 & 51,539 \\
GLM off & 5,885 & 21.8 & 2,545 & 17.9 & 48.4 & 14,238 \\
GLM high & 535 & 12.7 & 5,190 & 32.7 & 54.6 & 15,867 \\
GLM max & 535 & 22.4 & 12,905 & 40.9 & 61.7 & 31,526 \\
Luna off & 5,885 & 11.2 & 1,794 & 12.6 & 50.5 & 14,210 \\
Luna low & 535 & 9.0 & 2,188 & 31.8 & 58.3 & 6,884 \\
Luna medium & 535 & 9.2 & 2,884 & 35.5 & 59.3 & 8,122 \\
Luna high & 535 & 9.4 & 6,271 & 48.6 & 69.2 & 12,904 \\
Luna xhigh & 535 & 9.4 & 10,283 & 53.3 & 71.8 & 19,302 \\
Terra off & 5,885 & 7.8 & 1,632 & 26.5 & 54.0 & 6,152 \\
Terra low & 535 & 6.3 & 2,615 & 49.5 & 64.9 & 5,280 \\
Terra medium & 535 & 6.3 & 2,828 & 51.2 & 63.4 & 5,521 \\
Terra high & 535 & 6.4 & 4,143 & 54.4 & 69.3 & 7,617 \\
Terra xhigh & 535 & 6.6 & 6,653 & 58.7 & 70.3 & 11,335 \\
Llama off & 5,885 & 9.1 & 1,457 & 6.5 & 25.6 & 22,385 \\
Qwen off & 5,885 & 12.2 & 2,210 & 9.1 & 36.6 & 24,353 \\
\botrule
\end{tabular}
\end{table}

Within each model, the top level needs the most tokens per strict detection (Table~\ref{tab:cost}): Terra spends 6,152 tokens per strict detection with reasoning off and 11,335 at \texttt{xhigh}, and Terra \texttt{low} has the lowest ratio of any arm. Such a ratio counts the same easy bugs repeatedly.

\begin{figure}[htbp]
\centering
\includegraphics{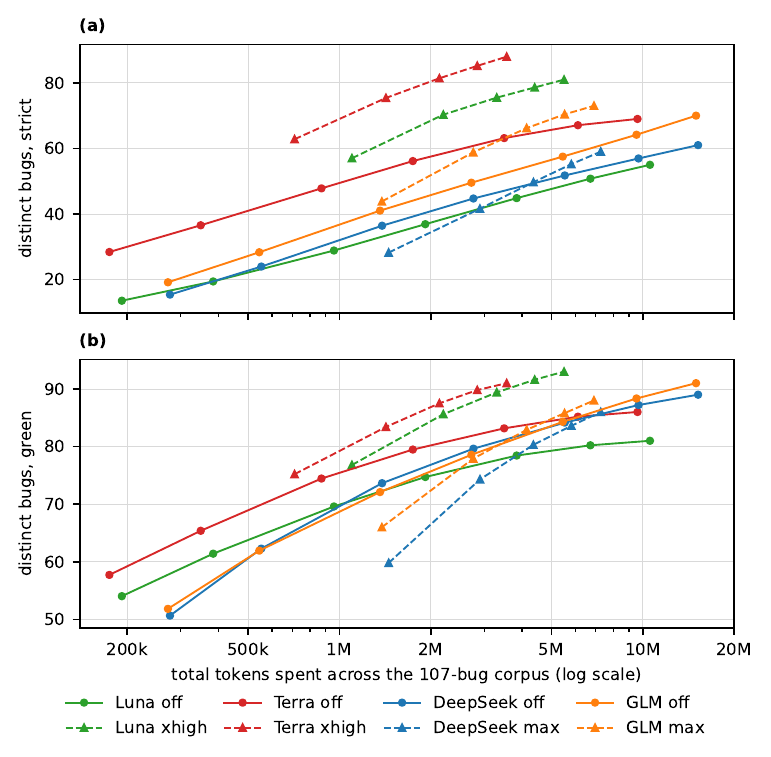}
\caption{How many distinct bugs a token budget is expected to find, (a) under strict detection and (b) under green detection. Circles are reasoning-off, with the 11 temperatures pooled, at 1, 2, 5, 10, 20, 35, and 55 generations per bug. Triangles are the top effort level, at one to five generations.}\label{fig:distinct}
\end{figure}

Counting distinct faults at a matched token budget can change the order of the arms (Figure~\ref{fig:distinct}), and the two detection measures change it differently. Under strict detection, which keeps the file as generated, the top effort level is ahead in 17 of 20 comparisons, 14 of them detectably, and the lowest level in 17 of 20, 15 detectably. On strict detection, five generations at the top level beat the 55 reasoning-off generations detectably on Luna and Terra and by an undetectable three bugs on GLM, at $1.9$--$2.7\times$ lower cost, and fall two bugs short on DeepSeek. Under green detection, which first removes the tests that fail on the fixed code, the top level is detectably ahead on Luna and on Terra, and on no other model. At one generation per bug, the top level falls behind extra samples on DeepSeek and GLM. The lowest level is ahead in 11 of 20 green comparisons, 7 of them detectably.

Under strict detection, the budget at which reasoning overtakes extra samples depends on the model: one top-level generation per bug on Terra, Luna, and GLM, and four on DeepSeek. On DeepSeek, below that budget, extra samples match reasoning or beat it. Under green detection, the lowest level takes the lead at one generation per bug on both GPT models, at five on DeepSeek, and at no budget on GLM. Llama and Qwen, absent from Figure~\ref{fig:distinct}, reach 31 and 40 of the 107 bugs on strict detection with all 55 generations per bug.

\begin{keyfinding}{RQ4}
At matched token budgets, the top effort level finds more distinct faults than extra samples in 17 of the 20 strict-detection comparisons. Under green detection it is detectably ahead only on Luna and Terra and falls behind on DeepSeek and GLM at one generation per bug, while the lowest level is ahead in 11 of the 20 green comparisons, 7 of them detectably.
\end{keyfinding}

\subsection{RQ5: reproducibility and effort settings}\label{sec:rq5}

\begin{figure}[htbp]
\centering
\includegraphics{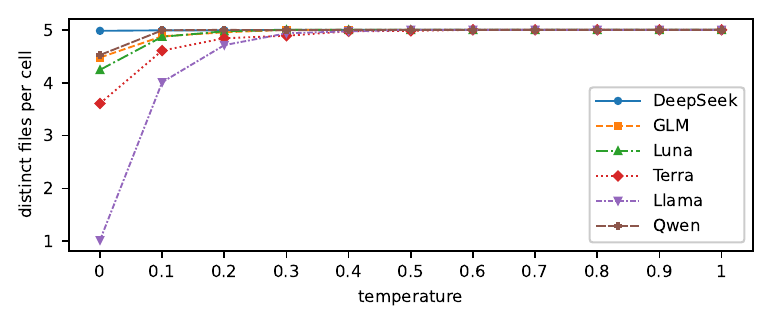}
\caption{Mean distinct generated files per five-generation cell across temperature. A value of 1 is fully deterministic, and 5 means every sample differed.}\label{fig:det}
\end{figure}

At temperature zero, with a different seed for each generation, five of the six models still do not reliably repeat the file (Figure~\ref{fig:det}). Llama returned identical output in 98\% of its cells, a mean of 1.02 distinct files out of five. The other five models produced between 3.61 and 4.98 distinct files, and four of them, DeepSeek, GLM, Luna, and Qwen, had no fully identical cell at all. No reasoning arm produced the same file twice in a cell.

Temperature zero is expected to reproduce the file, but on five of the six models it did not do so reliably. The experiment cannot separate two possible causes: the serving stack may not compute the next-token scores identically on every run, or temperature zero may not be decoded greedily, in which case the separate seed on each generation also changes the draw. \citet{he2025nondeterminism} counted 80 different completions in 1,000 greedy runs of this same Qwen3-235B identifier on one prompt, the most common appearing 78 times. If our five draws per cell behave like five of their 1,000, that gives 4.3 to 4.8 distinct files. Our count is 4.5, so the spread we see on Qwen is within what that nondeterminism already produces.

The same effort setting does not mean the same thing across vendors. OpenAI rejected \texttt{reasoning\_effort}${}={}$\texttt{max} with HTTP 400 on 535 requests for each GPT identifier we requested, while DeepSeek and GLM accepted \texttt{max}. The encoder DeepSeek publishes~\citep{deepseek2026encoding} accepts only \texttt{high} and \texttt{max}: \texttt{max} places a maximum-effort directive before the prompt, \texttt{high} adds none, and \texttt{low} is rejected. The API documentation~\citep{deepseek2026thinking}, as it stands now, treats \texttt{low} as a level in its own right. GLM's chat template~\citep{zai2026glmtemplate} maps every effort other than \texttt{high} to a Max directive: on a provider that serves the raw template, \texttt{low}$\equiv$\texttt{max}, although z.ai's API documentation~\citep{zai2026thinking} states that \texttt{low} and \texttt{medium} map to \texttt{high}. The mappings were taken from the files and documentation the vendors publish. Neither model was sent a \texttt{low} request. The GLM template has no \texttt{none} value, yet reasoning text is absent from all 5,885 reasoning-off generations, so the provider acts on \texttt{none} before the template is applied. Because we did not run the same model on two providers, a cross-provider behavioural difference is only an inference from these mismatches between the vendors' published files and their own documentation.

A model can become unavailable during a run, as \texttt{zai-org/GLM-5.2} did inside its \texttt{high} arm, answering HTTP 404 although the provider still listed it. A retry later completed the arm. The same OpenAI-compatible API does not list tokens the same way for every model: Nebius returns DeepSeek's reasoning text with a reasoning-token count of zero, so a zero in that field says only that those tokens were not listed on their own. The total field is reported the same way on both providers: it equals prompt plus completion on all 41,730 analysed generations, and every unweighted cost figure in this paper uses it.

\begin{keyfinding}{RQ5}
With a different seed for each generation, temperature zero made the files repeat consistently only on Llama (98\% of cells), while the other five models wrote 3.61 to 4.98 distinct files per cell. None of the reasoning arms asked for temperature zero, and none of them returned the same file twice in a cell.
\end{keyfinding}

\begin{keyfinding}{RQ5}
The same effort setting does not mean the same thing: OpenAI rejected \texttt{max} for both identifiers we requested while DeepSeek and GLM accepted it. DeepSeek's encoder rejects \texttt{low} and GLM's template maps it to maximum effort, yet both vendors' API documentation describes \texttt{low} otherwise, and we sent \texttt{low} to neither model.
\end{keyfinding}

\subsection{Sensitivity}\label{sec:sens}

Three alternatives to the 8-of-11 inclusion rule leave DeepSeek's four declines in place. Under a rule of three or more temperatures, the same five tests survive correction. Keeping only bugs measurable at all 11 temperatures brings in GLM's line-coverage decline ($-2.44$, $q=0.001$). Zero-scoring removes GLM's branch-coverage decline. Dropping one project at a time holds DeepSeek's coverage and mutation declines between $-8.02$ and $-5.10$, keras moving them the most, its green-detection decline between $-8.06$ and $-4.82$, and GLM's branch decline between $-3.73$ and $-2.39$.

Counting a green detection only when at least one failure on the buggy checkout is an assertion, an explicit test failure, or an expected exception that was not raised, removes 35.6\% of detections, from 19,454 generations to 12,523. The share that remains runs from 57.0\% on Llama to 67.9\% on GLM, and on each reasoning model the off arm and the top arm stay within 2.5 points of each other. Under that same rule the top level's green-detection gain shrinks, but it does not cross zero on any reasoning model. DeepSeek is the low end, $+6.8$ [$+1.9$, $+11.9$], and Luna the high end, $+14.4$ [$+8.4$, $+20.5$]. The gain still beats all 11 off temperatures, except on DeepSeek, where it beats 10, against 8 under the main measure.

RQ4 gives a prompt token and a completion token equal weight. Counting each completion token four times changes the strict comparisons little: the top level is still ahead in 15 of 20 and the lowest level in 15 of 20. On green detection, that same counting leaves the top level detectably ahead on Luna alone, and the lowest level ahead in 11 of 20, detectably so in 4.

\section{Discussion}\label{sec:discussion}

The six outcomes answer different questions about a generated test. On this sample, temperature is mostly a weak control. It lowers DeepSeek's green detection by 6.8 points across the sweep. On the tests that do not survive correction, the intervals bound the sweep to about 8 points or less but still allow a change as large as the base rate itself on Llama's strict detection (Section~\ref{sec:rq1}). This is a bounded null, not proof that temperature has no effect. On three of the four reasoning models, the top effort level moves all six outcomes, at a cost in tokens.

Coverage and mutation score agree with each other more than either agrees with green detection. On files with a green test, the reasoning gain in branch and line coverage still falls detectably short of the green-detection gain on all four models, and in mutation score on three, partly because those scores already stood above green detection, and so had less room to rise. The green-detection gain is not all inside the file either: more files acquire a green test, and an average that keeps only files with one leaves that part out. An evaluation that stops at coverage and mutation score can therefore understate the reasoning effect. Under zero-scoring some of those gaps remain on three models, and under detection limited to assertion failures on none.

DeepSeek, as served here, differs from GLM on the same provider: after correction four of its temperature declines remain, green detection among them, against one for GLM, and its coverage and mutation score show no detectable reasoning gain, whereas GLM's do. Separately, 4.3 of its 8.5 points of green-detection gain come from the extra files that now contain a green test (Section~\ref{sec:rq3}). We have no explanation for these differences. A scheduling artefact is ruled out for the temperature declines, because DeepSeek's temperature levels are interleaved inside one window (Section~\ref{sec:internal}). Serving precision does not match the pattern either: DeepSeek is served at FP8, as are Llama and Qwen, and GLM, the only Nebius model served at FP4, is not the outlier (Table~\ref{tab:arms}). Outside code, \citet{LI2025242} report that 4-bit weights moved performance by 10--20\% relative to 16-bit inference on three open models, yet barely changed how those models responded to temperature. We never ran this model on another stack, so we cannot separate the serving stack from the weights.

\textbf{For practitioners}: On Python functions of this size, setting temperature to 0, with a different seed for each generation, did not make generation reproducible on five of these six models, and raising it gives no detectable linear gain in detection on any of them after correction, and on DeepSeek it lowers green detection. How to spend the budget depends on what happens to the tests afterwards. If the file is kept as written, every test has to pass, and reasoning produces such files more often, so even the lowest effort level reaches more distinct faults than extra samples at the same budget in 17 of 20 comparisons. If a pipeline first removes the tests that fail on the current code, clean files count for less. The top level is then detectably ahead only on Luna and Terra, and at one generation per bug it falls behind extra samples on DeepSeek and GLM.

\textbf{For researchers}: A table that reports only coverage and mutation score can understate how much reasoning effort changes the result of a new test-generation method, and one fixed temperature cannot show whether that result still holds at other settings.

\section{Threats to validity}\label{sec:threats}

\subsection{Construct validity}\label{sec:construct}

Neither strict nor green detection is active fault-finding (Section~\ref{sec:measuring}). The model saw the fixed function, so a file that checks what that function does tends to fail once the defect is reintroduced: among clean files, 68--85\% also fail on the buggy checkout. Some detections are crashes rather than failed assertions. Of the detecting tests, 31.5\% fail on a \texttt{TypeError} or an \texttt{AttributeError}, and exception type cannot separate a crashing fault from a changed signature, although on youtube-dl~37, which supplies the most of these failures, the \texttt{AttributeError} is the defect's own symptom.

Suite size does not drive the results. Inside a bug, the number of tests written correlates with strict detection at $r=-0.050$ and with green detection at $r=+0.024$, so the smaller suites at the top level on three of the four reasoning models do not explain the strict multipliers (Table~\ref{tab:cost}). With line coverage and mutation score the correlations are $r=+0.019$ and $r=+0.023$, so the suite-size effect reported for earlier suites~\citep{10.1145/2568225.2568271,10.1145/3180155.3180183} does not drive these scores. Coverage and mutation score exist only for a file with a green test, and on DeepSeek the two scorings disagree on the sign of the coverage estimate (Section~\ref{sec:rq3}).

The numbers come from executing the tests. Where the guidelines ask for a human check of an adapted benchmark~\citep{baltes2027guidelines}, the subject filter and the comment strip are mechanical (Sections~\ref{sec:subjects} and~\ref{sec:prompt}).

\subsection{Internal validity}\label{sec:internal}

Reasoning-on and reasoning-off requests differ in fields other than effort. Table~\ref{tab:confound} records which of those differences threaten the attribution.

\begin{table}[htbp]
\caption{Differences between reasoning-on and reasoning-off requests. IU test is the intersection--union test of Section~\ref{sec:analysis}.}\label{tab:confound}
\scriptsize
\setlength{\tabcolsep}{3pt}
\begin{tabular}{@{}>{\raggedright\arraybackslash}p{0.22\linewidth} >{\raggedright\arraybackslash}p{0.46\linewidth} >{\raggedright\arraybackslash}p{0.22\linewidth}@{}}
\toprule
Difference & Fact & Threatens attribution? \\
\midrule
Token cap & Varied by model and request. \texttt{finish\_reason}${}={}$\texttt{length} 0.00\% on, $< 0.16$\% off. & No. \\
Temperature absent on on-arms & GPT and DeepSeek do not let reasoning requests change it, so it was not sent. GLM on-arms sent 1.0. & No at the top level if it lies in $[0,1]$, by the IU test, except DeepSeek green (8 of 11) and GLM line and branch coverage (10 and 9 of 11), which all beat temperature 1.0, the value GLM sent and Nebius documents as the default. \\
Sampling parameters & \texttt{top\_p}${}={}$1.0 and penalties 0 where sent. GPT and DeepSeek do not let reasoning requests change them. & No: part of reasoning on for GPT and DeepSeek. \\
Provider and transport & For each model, the off arm and the on arms were served by the same provider, over the same transport, and both GPT arms used OpenAI batch. & No. \\
Serving drift & 0--3 days between the off and on arms of a model. & Not eliminated, but bounded. \\
Treatment integrity & DeepSeek/GLM: no reasoning text in any of the 5,885 off generations, and reasoning text in all 535 of each on level. GPT: request field and mean completion tokens, off$\to$\texttt{xhigh} (Luna 995$\to$9,483, Terra 832$\to$5,853). & No: arms match their labels. \\
\botrule
\end{tabular}
\end{table}

The 11 temperatures were interleaved, and each model's sweep sits inside one window of about 90 minutes, so request order is not confounded with temperature. The reasoning arms ran outside that window: up to half an hour before it for Terra and an hour for GLM, within two and a half hours after it for Luna, and from half an hour to three days after it for DeepSeek.

Two faults in the mutation step of the harness affected the measurements before we fixed them. A race between mutmut workers wrote a false 0\% mutation score on some generations. A serial re-run replaced them, and 13 generations that still showed untested mutants were scored again. mutmut also edits the fixed checkout in place, so a run interrupted during a mutant left that mutant in place for the next generation. That happened on 11 bugs. The harness now restores the function before every generation, and the 4,289 analysed generations of those bugs that have a test file were evaluated again. All 2,646 generations touched by three further faults, 4 of them from a dropped pilot, were evaluated again, once those faults had been found and fixed. The pass-rate step had put the buggy checkout first on the import path of both runs, and on the three ansible bugs the fixed run therefore imported the buggy code. In scrapy, the project's own pytest configuration hid tests written in plain classes. A third fault was in extraction: 255 answers that opened their code fence twice came out as empty files.

\subsection{Conclusion validity}\label{sec:conclusion-validity}

The bounds in Section~\ref{sec:rq1} are per test, not bounds that hold over all 36 tests at once. They matter most where the base rate is lowest: Llama's strict-detection interval reaches $-8.1$ points against a rate of 6.5\%. With one family per model, DeepSeek's strict-detection decline would also survive (Section~\ref{sec:rq1}). The scoring rule also affects the result: under zero-scoring, GLM's branch-coverage decline no longer survives correction (Section~\ref{sec:sens}).

\subsection{External validity}\label{sec:ext}

Results are for 107 single-function Python bugs in BugsInPy, whose focal functions have a median of 18 non-blank lines as prompted, scored in 2026 on six named models. They do not extend to multi-function fixes, to languages other than Python, to temperatures above $1.0$, or to later versions served under the same names. Above $1.0$, earlier studies found accuracy and correctness falling on most tasks~\citep{renze-2024-effect,10967317,LI2025242}. This study compares configurations with each other, not with a search-based generator such as Pynguin~\citep{lukasczyk2023empirical}. The resource question that often motivates that comparison~\citep{baltes2027guidelines} is taken up inside the configuration space by RQ4. Shorter functions make a coverage ceiling easier to reach, so the reasoning gains may differ on broader faults, in either direction.

Training-data contamination remains open. Sample-level leakage for BugsInPy was estimated at about 11\% against StarCoder's pre-training data~\citep{zhou2025lessleakbenchinvestigationdataleakage}, high for a Python benchmark, while a second study rates its leakage risk as comparatively low~\citep{11028362}. The benchmark's fixes date from 2013 to 2020, years before these models were released, and the prompt shows the fixed function. We cannot separate a model that finds more faults because it is stronger from one that finds more because it has seen the fix.

\section{Related work}\label{sec:related}

\subsection{Evaluating LLM-generated tests}\label{sec:rw-eval}

\citet{ouedraogo2026prompt} compare prompting strategies for LLM unit-test generation, with temperature fixed, and name the missing buggy-versus-fixed oracle as a limitation of their study. \citet{10.1145/3832093} replicate the coverage--effectiveness question for LLM tests. \citet{vathana2026llmvshumanunit} compare human-written tests with tests that Gemini 2.5 Flash wrote with retrieved context. The comparison uses three Python benchmarks that between them include 29 BugsInPy bugs, and they report more faults found at nearly the same coverage. Our comparison is between configurations of six models. \citet{hamidi2026effectivetraditionaltestcriteria} find traditional criteria weak predictors of bugs in code that LLMs generated at temperature 0.8, with tests from one default configuration. \citet{konstantinou2026riskcodingtestingempirical} vary workflow order rather than decoding, and note that coverage does not track detection across that change. MUTGEN~\citep{11478734} feeds surviving mutants back into the prompt, and synthetic-bug feedback~\citep{wang2026knowledgeguidedsyntheticbugfeedback} does the same with bugs injected from historical bug mechanisms. \citet{10329992} ran TestPilot, their LLM test generator, on npm packages and reported coverage. \citet{leunig2026llm} showed that LLM test generation also works in Perl, a low-resource legacy language, on industrial IBM repositories and CPAN distributions, and reported pass rate and statement coverage.

SWT-Bench~\citep{NEURIPS2024_94f093b4} asks LLM-based methods, from direct prompting to code agents, to turn GitHub issues into tests, and a generated test scores if it fails before the ground-truth fix and passes after it, a close variant of the criterion LIBRO~\citep{10172763} uses for bug reproduction. SWT-Bench's criterion is our oracle, but it compares test-generation approaches that work across a whole repository, whereas we compare decoding settings on bugs confined to one function. Its main task gives the model the issue and the code before the fix, and only one ablation adds a fix to the prompt, either the golden patch or an incorrect one. Our prompt instead contains the fixed function (Section~\ref{sec:measuring}). Its one temperature sweep is an ablation of one prompting method on GPT-4, from $0$ to $0.7$, and reasoning effort is not a factor in the study.

On developer-written suites with suite size held fixed, coverage is not strongly correlated with how effective the suite is~\citep{10.1145/2568225.2568271}, and mutation score is only weakly correlated with real-fault detection~\citep{10.1145/3180155.3180183}. Mutant detection remains associated with real-fault detection when statement coverage is controlled for~\citep{10.1145/2635868.2635929}. \citet{shi2026coveragemutationblindspotanalysis} examine what these aggregate scores leave out for Java tests written by LLMs. Of their 14,320 tests, 19.7\% did not execute successfully, failing tests could still add coverage, and null, negative, or empty arguments were exercised far less often than booleans. We measure coverage and mutation score on green tests only (Section~\ref{sec:eval}).

\subsection{Temperature}\label{sec:rw-temp}

\citet{10.1145/3624032.3624035} used GPT-3.5-Turbo to write tests for 33 Java programs at temperatures from $0.0$ to $1.0$ in steps of $0.1$, the grid we use. They reported line coverage, mutation score, and how many suites built and ran at each setting, then merged the suites of all settings. \citet{11262355} kept ten of those programs and the same grid, with GPT-4o and Llama-3-70B, and recorded validity, coverage, mutation score, and whether a failing test pointed at a fault in the program. Neither study had a historical buggy checkout or a fixed checkout. Meta's TestGen-LLM~\citep{10.1145/3663529.3663839}, an industrial deployment, swept $0$--$1$, made temperature 0 the default because it did best for build, pass, and coverage, narrowly ahead of $0.2$ and $0.5$, and stated that it had no automatable fault oracle. \citet{10329992} kept TestPilot at temperature 0, observed that its responses still varied, and left a temperature sweep to future work, on the grounds that lower-probability completions might yield more interesting tests. \citet{renze-2024-effect} found no statistically significant effect of temperature between $0$ and $1$ on multiple-choice problem solving. On code generation, as opposed to problem solving, \citet{DODERLEIN2025112562} varied the prompt for Copilot, Codex, and StarCoder2, and the temperature as well for Codex and StarCoder2, since Copilot does not expose it. Tuning the two can raise success rates substantially, but the temperature that works best changes from problem to problem. On 548 Java methods, \citet{11025952} varied two GPT-4o controls, temperature and top-p, and the number of repetitions. Compared with top-p, temperature made little difference. Wherever we send top-p, we leave it at 1.0 (Table~\ref{tab:confound}). \citet{10967317} did not move temperature alone. On GPT-3.5-Turbo they crossed it, from $0$ to $2$, with the frequency and presence penalties, and scored 13 Python tasks by unit tests. Correctness held roughly steady up to $1.0$ and declined beyond that point. Their recommendation is to stay below $0.5$. Pooling many samples is one setting in which temperature can change the result. On five reasoning benchmarks, one of them for code, the same large number of samples solves more problems when the draws are spread over several temperatures than when every draw is taken at one temperature~\citep{wu2025roletemperaturesamplingtesttime}. RQ4's count of distinct faults is a sum of pass@$k$ across bugs. The reasoning-off curve in Figure~\ref{fig:distinct} is not drawn from one temperature: the draws behind it already come from all 11.

\subsection{Reasoning effort versus prompting}\label{sec:rw-reason}

Chain-of-thought prompting~\citep{NEURIPS2022_9d560961}, tree-of-thought~\citep{NEURIPS2023_271db992}, and related prompt wordings~\citep[e.g.][]{ouedraogo2026prompt} act through the prompt, not through an API effort control. \citet{ZUBAIR2026115708} compare reasoning \emph{models} on LLM-judged scenario tests at temperature 0.7, without executable tests or a real-fault oracle, and conclude that 3--5\% quality gains rarely justify a $3\times$ cost. Their comparison swaps models and judges scenarios, whereas we change the effort setting on one model at a time and run the tests. \citet{sun2026effortlevelichoose} change the effort setting on GPT-5.6 Luna, GPT-5.6 Terra, GLM-5.2, and five further models, on mathematics, science, terminal, and software-engineering benchmarks. A higher setting can be more accurate, but it often misses a task that some lower setting had already solved, and where every setting solves a task, the highest can cost as much as 42 times the lowest. \citet{qi2026benchmarkingllmagentsbehaviorally} have agents write the tests from requirements and change which agent writes them, which model it uses, and how much reasoning effort it is given. A test counts as behaviourally adequate only if it kills every mutant already killed by the developers' own test. The configuration that does best passes on 82.8\% of instances, yet is behaviourally adequate on 33.8\%. A larger agent adds little adequacy relative to its cost. In our study the gain from reasoning depends on the model. It appears as distinct faults at a fixed token budget: under strict detection, at the top effort level and at the lowest, and under green detection in only about half of the comparisons. In tokens per strict detection, only some GPT levels do better than reasoning off (Section~\ref{sec:rq4}). \citet{wani2026reasoningtaxtokeneconomics} propose a Token Economy Score of accuracy gain over token multiplier. Figure~\ref{fig:distinct} avoids a per-run ratio of that form by counting distinct faults at matched budgets. \citet{11768419} count the tokens in the code given to the model, not the tokens a generation spends, and generate the tests with one model at temperature 0.1. Code that scores higher on code health is only weakly linked to tests that work better. In Java and in C++, that healthier code is also passed to the model in fewer tokens. In Python that reduction disappears once file length is taken into account.

\subsection{Nondeterminism}\label{sec:rw-nondet}

Greedy decoding is not deterministic when server load varies. \citet{he2025nondeterminism} traced that behaviour to batch-size-dependent kernels and measured 80 unique outputs in 1,000 greedy completions from Qwen3-235B. \citet{10.1145/3697010} measured nondeterminism in code generation across 829 problems from three benchmarks and found that temperature zero reduces it without removing it. We find the same for unit-test files: temperature 0, with a different seed for each generation, does not consistently yield identical files for five of six models (Section~\ref{sec:rq5}).

\subsection{Summary}\label{sec:rw-summary}

Temperature has been swept for generated tests, but not together with an effort control, and outside bug reproduction~\citep{NEURIPS2024_94f093b4} not against historical buggy and fixed versions. Reasoning has been prompted~\citep{ouedraogo2026prompt}, or compared across models~\citep{ZUBAIR2026115708}, but not with an effort control on historical bugs. Coverage has failed to track detection across a workflow change~\citep{konstantinou2026riskcodingtestingempirical}, between generated and human-written tests~\citep{vathana2026llmvshumanunit}, and on tests written from buggy code, where branch coverage on QuixBugs reached about 87--95\% and still no defect was exposed~\citep{xue2026distinctdescriptionguidedbranchconsistencyanalysis}. To our knowledge, no prior study varies both temperature and reasoning effort, measures all six outcomes, detection against a buggy-versus-fixed oracle, and compares them by distinct faults at a matched token budget.

\section{Conclusion}\label{sec:conclusion}

On the 107 single-function bugs we studied, temperature mostly has little effect. After correction no linear temperature effect on pass rate survives, and the linear effects that do survive are declines on two models, DeepSeek's green detection among them. Reasoning effort is the setting that moves most of the outcomes. Coverage and mutation score, taken alone, miss part of that change: on the same files the branch-coverage and line-coverage gains are detectably smaller than the green-detection gain on all four models, as is the mutation-score gain on three, and neither score registers that reasoning adds files with a green test. Under zero-scoring some of those gaps remain on three models, and under detection limited to assertion failures on none. At temperature zero, with a different seed for each generation, only one model of six kept returning the same file, and the same effort setting does not mean the same thing for every vendor.

If the generated file is kept as it was written, reasoning effort reaches more distinct faults than extra samples at the same token budget in most comparisons, at the lowest effort level as well as at the top. If the tests that fail on the current code are removed first, the ranking changes. The top level is detectably ahead on two of the four models. On the other two, the top level already falls behind extra samples at one generation per bug. The lowest effort level is ahead in only about half of those comparisons. In both cases, detection should be scored with the buggy-versus-fixed oracle, which here measures regression detection (Section~\ref{sec:measuring}), and not inferred from coverage and mutation score alone. Future work should test bugs fixed after the models' training cutoff, use a numeric thinking budget where a vendor exposes one, and measure the same six outcomes on multi-function fixes.

\backmatter

\section*{Statements and Declarations}

\bmhead{Competing Interests}

The author has no relevant financial or non-financial interests to disclose.

\bmhead{Funding}

No funding was received for conducting this study.

\bmhead{Data Availability}

{\raggedright The replication package of this study is openly available on GitHub at
\url{https://github.com/simonleunig/llm-test-generation-temperature-reasoning}. It
contains the selected bugs, the pipeline code, the model settings, all requests
and model answers, the generated tests, and the results and logs of their
evaluation.\par}

\bibliography{sn-bibliography}%

\end{document}